\documentclass{egpubl}
\usepackage{eurovis2027}

\preprint                  %

\CGFccby

\usepackage[T1]{fontenc}
\usepackage{dfadobe}  

\usepackage{cite}  %
\BibtexOrBiblatex
\electronicVersion
\PrintedOrElectronic
\ifpdf \usepackage[pdftex]{graphicx} \pdfcompresslevel=9
\else \usepackage[dvips]{graphicx} \fi

\usepackage{egweblnk}

\usepackage{soul}
\usepackage{booktabs}
\usepackage{tabularx}
\usepackage{enumitem}

\providecommand{\Description}[1]{}

\providecommand{\it}{\itshape}

\newif\ifanon
\anonfalse
\ifanon
  \newcommand{\anonproject}{PROJECT-X}
  \newcommand{\anoncountry}{Country-Y}
  \newcommand{\anoninstitute}{Institute-Z}
\else
  \newcommand{\anonproject}{HAT MEPP}
  \newcommand{\anoncountry}{the DRC}
  \newcommand{\anoninstitute}{the University of Warwick}
\fi

\title[Constrained Integration of LLMs into Decision-Support Systems]%
      {Constrained Integration of LLMs into Interactive Decision-Support Systems: A Case Study on African Sleeping Sickness}

\ifanon
\author[Submission ID]{Submission ID: XXXX}
\else
\author[K. Allain et al.]
{\parbox{\textwidth}{\centering K. Allain$^{1,2}$\orcid{0000-0002-2632-2388},
        C. Shampa$^{3}$\orcid{0000-0002-4046-8973},
        E. M. Miaka$^{3}$\orcid{0000-0001-7624-7905},
        K. S. Rock$^{2,4}$\orcid{0000-0001-8414-7648}
        and C. Turkay$^{1,2}$\orcid{0000-0001-6788-251X}
        }
        \\
{\parbox{\textwidth}{\centering $^1$Centre for Interdisciplinary Methodologies, The University of Warwick, Coventry, United Kingdom\\
        $^2$Zeeman Institute for Systems Biology and Infectious Disease Epidemiology Research (SBIDER), The University of Warwick, Coventry, United Kingdom\\
         $^3$Programme national de lutte contre la trypanosomiase humaine africaine (PNLTHA), Kinshasa, Democratic Republic of the Congo\\
         $^4$Mathematics Institute, The University of Warwick, Coventry, United Kingdom\\
       }
}
}
\fi

\begin{document}

\maketitle

\begin{abstract}
Integrating large language models (LLMs) into visual analytics (VA) for high-stakes decision support raises a question of how much freedom to grant, and where. 
Our framework places each functionality of an LLM-aided VA system on two axes, the impact of a mistake and the epistemic novelty it can add, characterises candidate implementations on a four-level scale from deterministic response to free generation, and distinguishes functionalities that drive interaction from those that produce knowledge.
Designers can evaluate candidate implementations for each part of their system, weighing the benefit of granting the LLM more freedom against the negative impact of the errors that freedom permits. 
We apply the framework to a VA prototype for African sleeping sickness elimination in \anoncountry, developed through participatory workshops with programme staff. In this public health context, the LLM must be held at the constrained end of the scale, and we demonstrate how certain LLM generation can be appropriate for certain tasks.

\end{abstract}
\section{Introduction}
Visual analytics (VA) and decision-support platforms increasingly pair visualisations with conversational interfaces powered by large language models (LLMs), promising more intuitive access to complex data and model outputs for users without deep technical expertise \cite{shen_towards_2023} and shown to support key visual analytics processes such as on-boarding, exploration and guidance~\cite{zhao_leva_2025, zhao2025proactiveva}.
This usability comes with a clear trade-off: LLMs can generate unverifiable interpretations, mask uncertainty, and blur the line between grounded computation and probabilistic guesswork, putting operational decisions, institutional reputation and users' trust at risk~\cite{ji_survey_2023}. This paper presents a framework for VA system designers to navigate this trade-off when integrating LLMs into analytical workflows. 

One unique application area where the integration of LLMs in interactive visual decision support tools creates distinct challenges is elimination programmes for neglected tropical diseases (NTDs). In this context, outputs from complex predictive models are used increasingly to guide resource allocation \cite{behrend2020modelling}, spanning multiple stakeholders with divergent needs and operating under limited data and/or resource availability~\cite{vasconcelos2024accelerating}. 
Yet translating model outputs, even when visualised, into decisions remains a challenge for front-line practitioners, e.g. programme coordinators, health analysts, and budget managers, who must evaluate them without modelling expertise. LLMs offer opportunities to make VA tools usable and more accessible to these stakeholders. However, there are distinct risks: in public health and medical settings, recent work finds that whilst LLMs can provide useful information, a high proportion of responses are problematic or not factual \cite{draelos2026large, tiller2026generative}. Here, a fabricated or misleading output could misdirect resource allocation and increase disease burden. 

We take the position that integrating LLMs into such pipelines requires scrutiny not of what LLMs can do, but of what they should be allowed to do.  
 To our knowledge no established framework addresses how much generative autonomy should be delegated to an LLM at each stage of an interactive decision-support pipeline (Section~\ref{sec:llm-va}).
To that end, this paper presents a design framework for reasoning about LLM integration in such contexts. 
It places each implementation of a functionality on two axes. The first is the \textit{impact of making a mistake}, meaning how damaging an incorrect output would be. The second is \textit{epistemic novelty}, meaning how much original information or inference the output adds. It then grades the implementation on a \textit{freedom scale} from F0, deterministic response, to F3, free generation.
The framework is used by decomposing a ``role'' that an LLM can play into functionalities and assessing what novelty different implementations can provide and what negative impact each might incur.
Unlike graded models of machine autonomy \cite{parasuraman2000model, feng_levels_2025}, which rate how far a system can plan and act toward a goal, we grade generative autonomy at a functionality level: how much of the system outputs an LLM composes for each functionality in a pipeline.

We instantiate the framework in a prototype decision-support tool for teams working toward the elimination of {\it gambiense} human African trypanosomiasis (gHAT, commonly known as sleeping sickness) in the Democratic Republic of Congo (\anoncountry), integrating epidemiological visualisations, a retrieval-augmented knowledge base, and LLM-driven statistical annotation. 
Development was shaped by three in-person participatory design workshops with \anoncountry{} national programme staff, and the prototype was evaluated with \anonproject{} modellers and programme staff.
To our knowledge, this is the first integration of an LLM and interactive data visualisations into decision support for an NTD elimination programme and a first attempt to develop a design space for systematically yet opportunistically constraining LLM integration within high-stakes VA systems.

This paper makes three contributions, in order of importance: 
(1) a novel framework for reasoning about LLM autonomy in high-stakes decision support that supports the designer to make calculated decisions about the risks and rewards of granting an LLM freedom for their context; 
(2) a design study of a VA prototype providing an example of the framework in the gHAT elimination context in which the LLM's freedom is set separately for query interpretation, graph annotation and contextual synthesis; 
and (3) a formative evaluation with modellers and programme staff, together with a reflective account from participatory workshops of how the framework shaped integration and implementation decisions.

\section{Related work}
\subsection{LLM integration in VA and decision support }
\label{sec:llm-va}
A growing body of work integrates LLMs into VA systems to lower the expertise required to interrogate complex data. 
Much of this work targets the natural-language interface, translating a user's query into an analytic specification or a visualisation, so that users need neither navigate an interface nor master a query language.
Earlier natural-language interfaces such as NL4DV \cite{narechania_nl4dv_2021} bounded their output by a specification language rather than generating it \cite{shen_towards_2023,voigt_why_2022,hoque_natural_2025}.
A second strand embeds LLMs throughout the analytic workflow. LEVA, for instance, supports onboarding, exploration and summarisation across a session \cite{zhao_leva_2025}, and reviews map the roles generative models can play across the visualisation pipeline \cite{yang_foundation_2024, hutchinson_foundation_2025, basole_generative_2024, brossier2026state}. Benchmarks now also assess whether LLM-produced visualisations are correct and faithful to the underlying data \cite{chen_viseval_2024}.
This literature asks what LLMs can do in VA. Our concern is how much generative freedom they should be granted, a question that matters more when the output informs consequential decisions rather than exploratory sensemaking.
Some systems already answer this question in part. EpiNarrate, for instance, computes COVID-19 scenario projections deterministically and leaves only their write-up to the LLM \cite{datta2026epinarrate}. Such choices, however, are made and justified for a single system, and the reasoning does not carry over to others. What is missing is a transferable method for making them functionality by functionality.

\subsection{Decision-support tools for public health and NTD programmes}
\label{sec:ntd-tools}
NTD programmes operate against substantial World Health Organization (WHO) guidance \cite{noauthor_ending_2021}; for gHAT, separate publications cover interventions, treatment and the verification of elimination \cite{who2013control, world2024guidelines, world2023criteria}. Some decisions are fixed, such as how long active screening must continue in a village after a case is detected.
Other gHAT decisions are left open, among them where vector control should be deployed, and if and where to screen within historical foci to increase confidence that elimination has been met \cite{franco_elimination_2024}.
Programmes resolve these according to local context, and their choices are shaped by the tools available to them, the personnel trained to use them, and the budget available to them \cite{world_health_organization_global_2025}. 
For gHAT, where only those who test positive are treated---unlike many NTDs where mass treatment is an intervention---forecasts of future cases can inform how much drug stock is needed and where.

Several digital tools present epidemiological model outputs so that programme staff and funders can explore strategy options, including for malaria \cite{sherrard2022optimising}, lymphatic filariasis \cite{irvine2017making} and gHAT \cite{antillon_cost-effectiveness_2024, huang2026transmission, antillon2023health} (links in Section~S2 of the supplementary material). They differ in how much control users have over model inputs, and in whether outputs are computed live or drawn from a pre-simulated set validated by modellers. To our knowledge, none of the tools available integrates an LLM.

\subsection{Human–AI delegation, autonomy, and levels of automation}
\label{sec:autonomy}

The question of how much of a task to delegate to a machine has an established answer in human factors: automation is not a single setting applied to a system as a whole, but a level that can be selected independently for distinct stages of processing, namely the acquisition of information, its analysis, the selection of a decision, and the implementation of an action \cite{parasuraman2000model}. 

The single-scale view, on which more automation means less human involvement, has been questioned: automating a step reconfigures the human role rather than subtracting from it \cite{dekker2002maba}.
Autonomy is accordingly better characterised along several dimensions than as a single continuum \cite{bradshaw2013seven}. Automation level and human control are separable rather than opposed, and the design target is the region where both are high \cite{shneiderman2020human}.
Closest to our concern are delegation interfaces, in which an operator sets how much latitude a system is granted rather than accepting a fixed level \cite{miller2007designing}, and related designs that pursue capability and control together through mixed-initiative exchange \cite{horvitz_principles_1999} or shared representations in interactive data systems \cite{heer2019agency}.
The latitude granted in our framework is set at design time, as a property of the computational pipeline, rather than delegated at run time by an operator. 
The stages over which it is set also include generative ones, which the levels-of-automation lineage does not address, since its four stages describe degrees of acting on information rather than producing content. 

LLM-based agents have revived the levels-of-autonomy question, producing taxonomies that grade how far an agent may proceed unsupervised \cite{morris2023levels, cihon2025measuring, mitchell2025fully}. These taxonomies are often concerned with actions: the freedom to invoke tools, execute plans, and change some external state, calibrated to the tightness of human oversight and to the risk that such action carries \cite{cihon2025measuring, chan2023harms}. 
Our problem differs in two ways. We constrain an LLM's capabilities functionality by functionality, so that a step retrieving a document and a step composing an answer from it need not be granted the same latitude. And our outputs can be epistemic as well as action-oriented: selecting a chart type in response to a query is an action, whereas a synthesis of related documents supporting a chart's interpretation is an epistemic output.

\subsection{Reliability, provenance, and trust in generative systems}
\label{sec:reliability}

Generative outputs carry well-documented risks, which matter most when the output informs a public health decision. The first risk is hallucination: LLMs produce fluent and plausible text that is unfaithful to any source or simply false \cite{ji_survey_2023}. Second is provenance opacity: even systems built to cite their sources frequently attach citations that do not support the claims they accompany \cite{liu2023evaluating, rashkin2023measuring}. Third is uncertainty distortion: an LLM's expressed confidence is poorly calibrated and tends towards overconfidence \cite{xiong2024can, kadavath2022language}. In a decision-support setting, a confidently phrased, apparently sourced statement may therefore be fabricated, misattributed, or falsely precise.

Work on LLMs in VA pursues capability without a principled account of delegation (Section~\ref{sec:llm-va}), programme tools still need specialised interpretation (Section~\ref{sec:ntd-tools}), and autonomy taxonomies grade how far a system may act but not how far it may generate (Section~\ref{sec:autonomy}). We aim to fill this gap by establishing how much generative freedom an LLM should be granted at each step of a decision-support pipeline.

\section{Context: Sleeping sickness elimination and its decision landscape}
\label{sec:context}

This paper grounds itself in a participatory design study conducted as part of \anonproject{}, an international research project on gHAT modelling and data visualisation across several African countries.

\subsection{The modelling-to-decision pipeline in gHAT}
gHAT is a parasitic disease caused by \textit{Trypanosoma brucei gambiense} and transmitted through the bite of infected tsetse (flies).  An infected person may carry the parasite for months or years with few or non-specific symptoms, undetected whilst still contributing to transmission. Reported case numbers are therefore a delayed and partial signal of underlying infections in the community. Globally reported cases have fallen steeply over the past two and a half decades (from 37,385 in 1998 to 546 in 2024), with \anoncountry{} accounting for 57--91\% of the annual global cases during this period \cite{WHOGHO2024data}.  
The WHO targets elimination of transmission by 2030 \cite{world2023criteria}.

Cases are reported by detection mode, distinguishing active screening, where mobile teams test populations in selected villages, from passive detection, when patients present at a health facility \cite{who2013control}. Modelling is able to estimate quantities that cannot be directly observed, such as new infections, deaths outside healthcare, and burden denominated in disability-adjusted life years (DALYs) \cite{ntd2020insights}.
Interactive interfaces with user guides have been created to help programme staff and donors explore gHAT model outputs for several countries \cite{antillon_cost-effectiveness_2024, huang2026transmission, antillon2023health, kagbadouno2026evolution}. However, users cannot tailor the layout of the visualisations (such as plotting two graphs side by side) or ask natural-language questions.
We build on the transmission modelling and health-economic results of Antillon et al.~\cite{antillon_cost-effectiveness_2024} for \anoncountry{}. 
That study fitted transmission models to case data at the health-zone level (approximately 250,000 people) to estimate past and future transmission, the expected year of elimination of transmission, and the cost-effectiveness of alternative strategies. These outputs inform which health zones require enhanced interventions to meet the 2030 goal. Results are produced per health zone, can be aggregated to coordinations (groups of around thirty health zones) and to the country, and cover the past, the present and projections.

The principal difficulty lies in translating such modelling outputs into operational decisions. A projection of cases for a health zone, or a cost-effectiveness comparison between strategies, may be exactly what the modelling can deliver, yet still require interpretation and contextualisation before it can guide an action on the ground. 
This draws on expertise that front-line decision-makers, who are often trained in medicine rather than modelling,
may lack, particularly in assessing key aspects such as uncertainty~\cite{hadley2025visual}.
The consequence is limited adoption of modelling results, and with it a lost opportunity to accelerate progress towards elimination and increase programme efficiency.

\subsection{Participatory design process}

The coauthors are a collaborative group of mathematical modellers, computer scientists and members of the national gHAT programme in the DRC. We worked
to identify key constraints, requirements and the ``sites'' for integrating an LLM, and to co-design and evaluate the resulting tool. This was done primarily through workshops, but other interactions across \anonproject{} with a broad range of stakeholders also influenced design decisions.

\label{sec:workshops}
As detailed in the supplementary material (Table~S1), three co-design workshops including members of the gHAT programme from \anoncountry{} were held over fifteen months.
The first workshop, held at an international conference with the gHAT programme director of \anoncountry, served as scoping and stakeholder alignment, establishing which problems were worth addressing, while the subsequent sessions, held with programme staff in their own country, refined that direction into requirements. The first two worked from an existing published interface \cite{antillon_cost-effectiveness_2024}, with the second also presenting a static prototype of what we intended to build. The third introduced a working prototype that inferred intent from typed queries, and participants attempted to operate it themselves. 
Since the third workshop, further synchronous and asynchronous online discussions have provided user feedback on the final iterations of the prototype.

\textit{Ethical considerations and approval: }Participation was voluntary and informed, with the option to withdraw at any point, and sessions were held with the agreement of \anoncountry{} gHAT programme's leadership. 
No participant or programme data is passed to the LLM at any stage. The LLM processes only publicly available modelling outputs and documents, and infers user intent in order to pass queries to a closed, preprogrammed pipeline.
Ethics approval for secondary analysis of the epidemiological programme data was granted by \anoninstitute{} (BSREC 80/21-22).

\label{sec:methods-in-session}
The dominant mode across all workshops was a cycle of review, critique and discussion. We presented artefacts as discussion prompts, participants critiqued them against how they currently work, and we then worked through the pipeline step by step to establish where LLM involvement was appropriate. Each session opened with a briefing on AI, the errors such systems make and the ways an LLM appears in the prototype, and closed with open discussion and recommendations.
\label{sec:analysis}
All sessions were conducted and noted in French, the programme's working language, and translated into English by the first author, a native French speaker present at every session, using an LLM as a first pass and checking each output against the original.

The workshop material comprises the session notes, our own observations, the dashboard arrangements participants produced, and the anecdotes they offered about their own practice. It was organised under six headings derived inductively from the early sessions \cite{braun2006using} and applied consistently across sessions, following the framework method \cite{gale2013using} (headings listed in the supplementary material). Two of the authors, one working on the application domain and one a specialist in visualisation, data science and AI, carried out the categorisation.

The categorised material informs the description of the setting (Section~\ref{sec:context}), the framework (Section~\ref{sec:framework}) and the prototype (Section~\ref{sec:prototype}), rather than being reported as findings in its own right. The workshop materials are reported in the supplementary material.

\subsection{Stakeholders, requirements and key challenges}

Within the national gHAT programme, several distinct types of positions carry different decision responsibilities. The \textit{National Directorate} sets strategic priorities, allocates available resources, and tracks progress towards elimination. 
\textit{Provincial coordinators} plan interventions in priority health zones. \textit{Operational teams}, namely those responsible for active and passive screening and for vector control, target the villages to cover, organise screening itineraries, and optimise the deployment of vector control activities. 
\textit{Technical and financial partners} orient their investments and assess the potential impact of alternative strategies. 

In the workshops, the same model output served different users differently. The predicted number of future cases per health zone could guide how much medication to order and where to send it at the national level, the planning of active screening or vector control at the coordination level, and, for a funder, whether additional interventions justify additional funding. This diversity of roles and information needs makes the context particularly suited to mechanisms facilitated by LLMs.

\label{sec:challengesRoles}
The workshops, primarily W1 and W2, surfaced five key challenges, which motivate our framework and how we integrate LLM capabilities:
\begin{itemize}[leftmargin=0.15em,itemsep=0pt,topsep=2pt,parsep=0pt]
    \item[] \textbf{C1:} delivering high levels of accuracy due to high-stakes, high-risk decisions
    \item[] \textbf{C2:} accommodating varying levels of data, model and technological literacy
    \item[] \textbf{C3:} supporting multiple stakeholders with varying interests, needs and time availabilities
    \item[] \textbf{C4:} communicating uncertainties and modelling assumptions made due to limited data and information availability 
    \item[] \textbf{C5:} providing rich data-driven and contextual information to help form and justify decisions
\end{itemize}

These challenges are the ``sites'' for integrating an LLM. From the same workshops, we identified five \textit{roles} (\textbf{Rn}) that LLM-supported methods can play to improve the usability and longer-term adoption of a gHAT decision-support system:
\begin{itemize}[leftmargin=0.15em,itemsep=0pt,topsep=2pt,parsep=0pt]
    \item[] \textbf{R1, Context Provision: }providing relevant context, such as existing research or modelling assumptions, to help the interpretation of data and models 
    \item[] \textbf{R2, Task Inference: }inferring what the users are trying to achieve and providing relevant responses adaptive to their job, needs and tasks
    \item[] \textbf{R3, Data and Model Literacy: }providing explanations and additional supportive meta-information to help users to interpret the data and models 
    \item[] \textbf{R4, Interface Mediation: }
    selection and arrangement of visual forms, so that outputs are presented in a way the reader can interpret
    \item[] \textbf{R5, Data-driven Insight: }extracting key insights from data and other information sources and harmonising them in an integrated way. 
\end{itemize}

\section{A Framework for LLM Integration in high-stakes interactive decision support}
\label{sec:framework}

Our framework helps designers of LLM-empowered, data-driven decision-support systems decide how freely an LLM should generate new content and information. We developed it iteratively based on the automation and human–AI literature (Section~\ref{sec:autonomy}), the challenges participants expressed in the workshops (Section~\ref{sec:workshops}) and our experience of developing the functionalities (Section~\ref{sec:prototype}), and present it as a \textit{design thinking tool} for the development cycle.

\begin{figure}
    \centering
    \includegraphics[width=\linewidth]{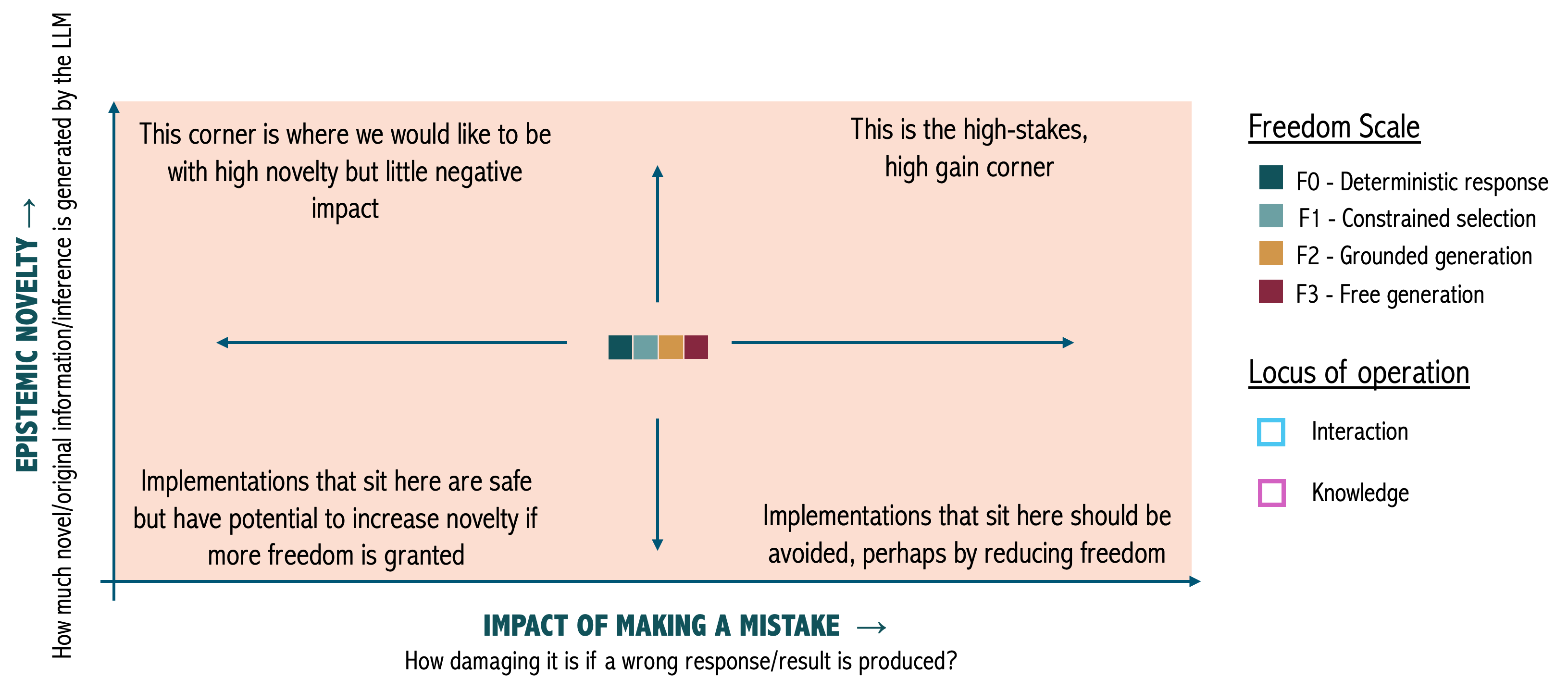}
    \caption{The framework is read as a 2D space. An implementation of a functionality is placed by how damaging a wrong output would be (x-axis) and how much novel information its output contains (y-axis); an implementation is drawn at that position as a block. The block colour denotes the freedom levels it occupies. Each block has a coloured border denoting the locus of operation: cyan for implementations that aid interaction or magenta for implementations that are focused on communicating knowledge. 
    }
    \Description{Diagram of the design-space framework as a two-by-two plane. The x-axis is "impact of making a mistake" (how damaging a wrong response is), increasing left to right. The y-axis is "epistemic novelty" (how much novel information or inference the output adds), increasing bottom to top. Annotated text in each quadrant describes its interpretation: bottom-left, "Implementations that sit here are safe but have potential to increase novelty if more freedom is granted"; bottom-right, "Implementations that sit here should be avoided, perhaps by reducing freedom"; top-left, "This corner is where we would like to be with high novelty but little negative impact"; top-right, "This is the high-stakes, high-gain corner". At the centre of the plane, a small horizontal row of four coloured blocks illustrates an example implementation, using the colour legend "Freedom Scale" on the right: dark teal for F0 deterministic response, teal for F1 constrained selection, gold for F2 grounded generation, and dark red for F3 free generation. A second legend, "Locus of operation", shows two outline colours, cyan for Interaction and magenta for Knowledge, used to border the blocks according to which locus each freedom level belongs to.}
    \label{fig:framework}
\end{figure}

\subsection{The design space}

In line with the automation literature~\cite{parasuraman2000model, bradshaw2013seven}, we argue that decisions on an LLM's generative role in a decision-support tool should be made per \textit{functionality} rather than for the system as a whole.
The amount delegated changes what a functionality does~\cite{dekker2002maba} and how much an LLM error in it can matter, so the right amount differs between functionalities.
For example, see Annotation Selection in Section \ref{sec:prototype-three}, Figure \ref{fig:implementations}b with three reasonable implementations compared.

The first axis ($x$-axis) records how damaging a wrong output would be for a specific implementation: ``impact of making a mistake''. 
The axis reflects an error's effect on the next functionality and its consequence for the user, such as communicating wrong, decision-critical facts.
An output that is read, acted upon, and hard to reverse sits far to the right; one that is easily checked or quickly corrected sits left. The axis is continuous, and it bounds the choice made later, since the more a mistake would cost, the less of the output can safely be left to the LLM \cite{parasuraman2000model}. 
Impact is the immediate consequence of a functionality's own error, not the sum of what follows downstream: the designer takes each functionality in turn, with the inputs it actually receives. 
For example, if \textit{Parameter Extraction} (Table~\ref{tab:functionalities}) misreads the location in a query, \textit{Graph Generation} displays the wrong graphs; the error counts against \textit{Parameter Extraction}, not \textit{Graph Generation}.
It remains contextual for that reason: the same functionality can weigh more in one system than in another, depending on what surrounds it, and the designer decides how to divide the system into functionalities.

The second axis ($y$-axis) is \textit{epistemic novelty} that we define as the level of new context, content or information that is generated beyond the already existing material and knowledge that the system has access to. 
On the lower end of the epistemic novelty scale are functionalities whose outputs re-present information that already exists, e.g. listing data statistics that are already reported in a data sheet. 
In the middle are outputs whose content is new but fully determined by known material and a known process, such as a statistic computed from the loaded data and reported as a sentence. 
At the far end, an output goes beyond anything the system supplied, drawing on the LLM's own knowledge inherent from its training, so that no material in the system directly grounds it. An example of this within the gHAT context could be an LLM function interpreting a forecast about future cases in one health zone and recommending which villages to perform active screening in, despite no explicit modelling having been done at the village scale. 

The axis is continuous and the same functionality can be built to sit at
different points. A high position is usually where an implementation makes greater use of an LLM's inference and generative capabilities, as is the case in the strategy recommendation example above. 
Whether an implementation is preferable depends not only on the novelty it adds but also on the potential impact of its errors. Positions on both axes are relative rather than measured: we placed implementations by comparing them with one another, and the populated design space (e.g., Figure \ref{fig:implementations}) conveys overall design structure rather than precise measurements on individual implementations.

\subsection{Characterising an implementation}
Two further concepts, the \textit{freedom scale} and the \textit{locus of operation}, characterise an implementation so that it can be placed on the design space.
The freedom scale helps design and assess an implementation through how much freedom it grants the LLM, i.e., how much of the output the LLM itself composes without constraints. 
Our early workshops asked only whether a functionality should use an LLM, a binary framing that equated an LLM choosing from a fixed list with one writing prose. The four levels below, drawn from those workshops and from implementing the gHAT functionalities, separate such cases:
\begin{itemize}
    \item \textbf{F0, Deterministic response}: the LLM composes nothing at the functionality, which is discharged by fixed code, an authored artefact, or a deterministic procedure.
    \item \textbf{F1, Constrained selection}: the LLM selects from a set enumerated in advance, returning an identifier rather than composing anything, such as a function name, an attribute, a document, or a branch.
    \item \textbf{F2, Grounded generation}: 
    the LLM composes an output, but is instructed to draw every element of it from material supplied at run time,
    whether a retrieved passage, a computed value, or the user's own words.
    \item \textbf{F3, Free generation}: the LLM composes without that requirement, drawing on the regularities acquired in training, so that the output may contain elements present in nothing supplied to it.
\end{itemize}
The scale is independent of epistemic novelty. A deterministic implementation can produce a proposition that did not exist before, as a computed statistic does, while an implementation given full latitude can merely restate a retrieved document. 
An implementation is F2 when the LLM is instructed to compose only from the supplied material, as when it rephrases a query or summarises retrieved passages, so that each element can be traced to a source and checked against it. Where the instruction lets the LLM go beyond that material, for instance to answer a question from its own knowledge, the implementation is F3.

\textit{Locus of operation} refers to where a functionality is located operationally within an interactive decision support system. In the \textit{Interaction} locus, it drives the system, selecting a function, a visualisation or filtering data. The \textit{Knowledge} locus deals with generating information that is then used as visual or textual content to be presented to users. Whether an implementation is placed within an Interaction or Knowledge operation changes the implications of errors and informs the potential safeguards to be put in place even if the freedom scales are the same. 
Interaction operations can be \textit{safeguarded} by checks before an action takes effect, for instance by verifying that a requested analysis exists for a location before displaying it. Knowledge outputs are harder to verify completely, so a disclaimer may be the only mitigation, as we chose for LLM-based synthesis (Section~\ref{sec:prototype-three}).

\subsection{Using the framework}
\label{sec:using}
The framework does not compute how much freedom a functionality should receive but rather puts it across what is at stake in granting different levels of freedom. 
In practice, a designer can apply the framework in five steps:
\begin{enumerate}[leftmargin=1.2em,itemsep=0pt,topsep=2pt,parsep=0pt]
    \item \textit{Decompose.} Divide each role the system plays into functionalities fine enough that each could be implemented at a single freedom level.    
    \item \textit{Enumerate candidates.} For each functionality, list plausible implementations at different freedom levels and note the \textit{locus} of each.
    \item \textit{Place.} Position each candidate implementation by the immediate consequence of its error, given the inputs it receives, and by how far its output goes beyond material the system already holds.
    \item \textit{Choose and safeguard.} Prefer the lowest freedom that still delivers the novelty required; where acceptable outputs can be listed in advance, use selection rather than composition. Pair the choice with safeguards suited to its \textit{locus}: checks before an action takes effect for Interaction, and visible sources with statement-level labels for Knowledge.
    \item \textit{Review the whole.} Place all chosen implementations together to see where risk concentrates and where room for novelty is left unused, and revisit these placements with stakeholders.
\end{enumerate}
Figure~\ref{fig:implementations}b illustrates steps 2--4 for one functionality, and Figure~\ref{fig:implementations}a step 5 for our prototype (Section~\ref{sec:prototype}).

\section{Implementing the framework}
\label{sec:prototype}

\subsection{The prototype system}
\label{sec:prototype-system}

\begin{figure}
    \centering
    \includegraphics[width=1\linewidth]{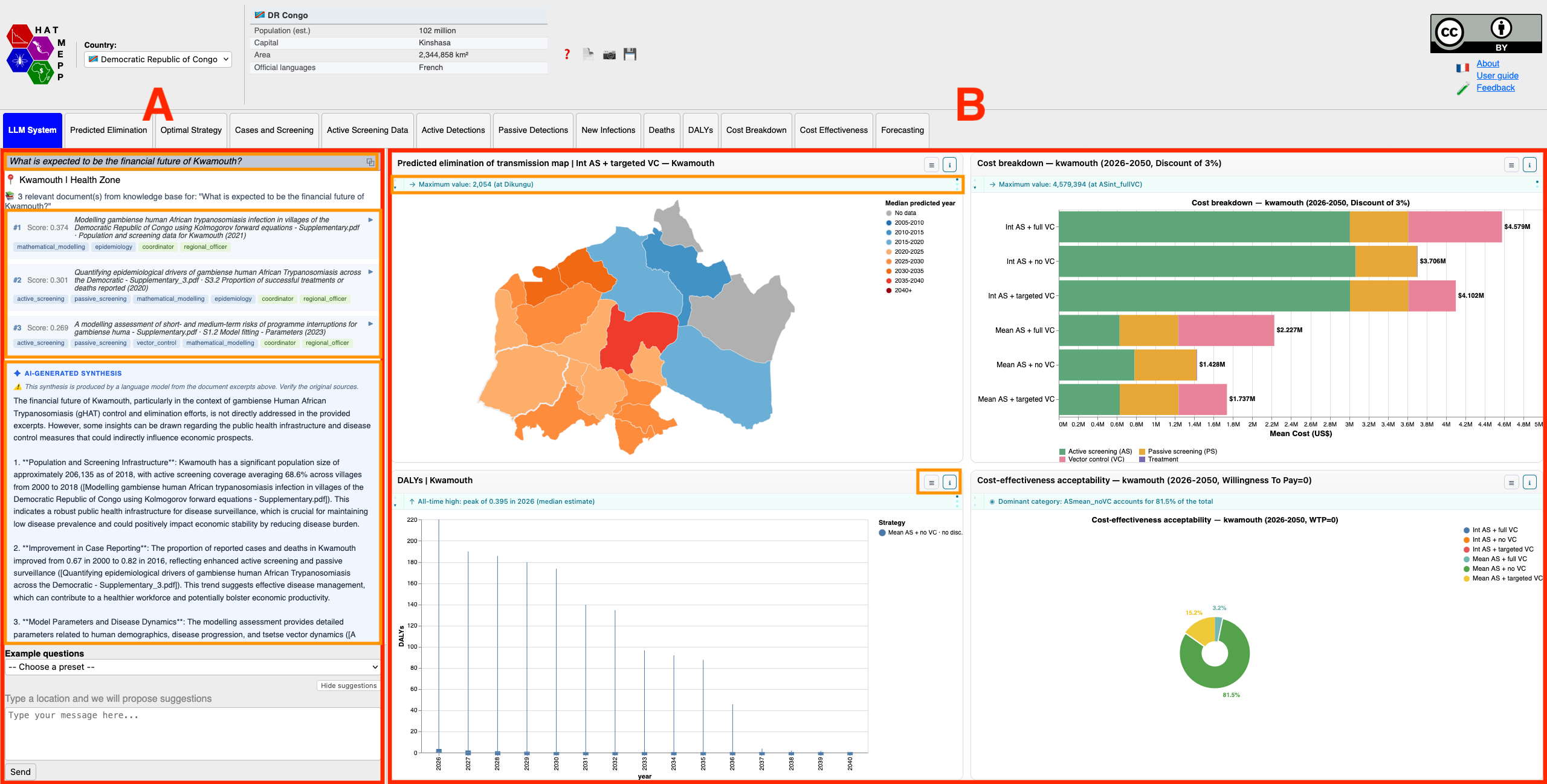}
    \caption{Our prototype, separating generated text from computed values. (A) The LLM panel: query input, extracted parameters, retrieved chunks with relevance scores, and a synthesis labelled as AI-generated. (B) The dashboard: graphs selected from the model outputs, each annotated with a statistic, with the full computed set and graph parameters behind the card's buttons.}    
    \Description{Screenshot of the prototype interface split into two outlined regions. Region A (left) is the LLM system panel: query input, extracted attributes, three retrieved knowledge-base chunks with relevance scores, and a highlighted AI-generated synthesis below. Region B (right) is the dashboard: tabs for different model outputs and four cards (elimination map, cost breakdown, DALYs, cost-effectiveness), each with a highlighted statistic and expand/info buttons.}
    \label{fig:visandllm-example}
\end{figure}

Building on the results of the stakeholder workshops, in particular the key challenges and roles described in Section~\ref{sec:challengesRoles}, and using our framework for design decisions, we developed a prototype that we iteratively refined throughout the project. 
Our prototype is available at \url{https://hatmepp.warwick.ac.uk/VisAndLLM/VisAndLLMv1/}. The figures show the evaluated version, which has since been updated to address the modellers' remarks (Section~\ref{sec:evalmodellers}). The code of the evaluated version, with the model outputs it displays, is available on Zenodo~\cite{allain2026supplement}.
The dashboard draws on a fixed repertoire of chart and data combinations: choropleth maps for comparisons across health zones, box plots for projections so that model uncertainty remains visible, stacked bars for cost breakdowns, and acceptability charts for cost-effectiveness (Figure~\ref{fig:visandllm-example}). 
The LLM can influence which of these is shown, but never how a value is encoded. 
Behind the interface, a query passes through a sequence of discrete steps before any result reaches the display, in line with the granular approach of Section~\ref{sec:framework}, so that each implementation can be assessed in isolation and the downstream impact of an error mitigated.
Even though our implementation decisions are varied in terms of freedom scales, there are a number of principles we follow: i) every numeric value the user sees is computed by deterministic code from precomputed model outputs, 
ii) for functionalities involving numeric data, the LLM is confined to choosing among predefined options or writing text from content it has been given, 
iii) the LLM never produces or alters a numeric value shown to the user, and iv) no programme data is passed to it.
These principles are informed by stakeholders' preferences and mandates from the data owners.
The prototype is a Flask/JavaScript application that renders charts with Vega-Lite. Its LLM steps use OpenAI GPT-4o (and GPT-4o-mini for lighter calls), retrieval uses Voyage AI \texttt{voyage-3} embeddings in a ChromaDB index, and chart statistics are computed with SciPy and \texttt{ruptures}.

\subsection{From roles to functionalities}
\label{sec:prototype-functionalities}
We follow here the process in Section~\ref{sec:using} and use the five roles (Section~\ref{sec:challengesRoles}) as the base for a division fine enough to compare implementations against one another. For instance, {\it R1: Context Provision} covers the retrieval of document chunks and the writing of a summary from them. These two functionalities warrant different freedom levels hence, we split them into two. We divided the five roles into the ten functionalities listed in Table~\ref{tab:functionalities}, each implemented as a unit and then brought together in that sequence.

\begin{table*}
\centering
\footnotesize
\setlength{\tabcolsep}{4pt}
\begin{tabularx}{\textwidth}{@{}>{\raggedright\arraybackslash}p{3.1cm}c>{\raggedright\arraybackslash}X@{}}
\toprule
Functionality & Freedom level & What it does, and why at this level \\
\midrule
\multicolumn{3}{@{}l}{\textbf{R1: Context Provision}} \\
Knowledge Base Extraction & F0 & Returns the three chunks closest to the query by embedding similarity. No LLM is involved \\
LLM Synthesis & F2--F3 & Summarises the retrieved chunks (F2) and answers the query from them (F3). Held by the curated knowledge base and by displaying the chunks alongside \\
\addlinespace
\multicolumn{3}{@{}l}{\textbf{R2: Task Inference}} \\
Scope Classification & F1 & Routes the query to precise data or to an open investigation. A wrong route is visible at once \\
Parameter Extraction & F0--F1 & Labels from a closed set (F1), with geography matched deterministically (F0). An error costs a second query \\
Query follow-on & F2 & Rewrites a dependent query from the user's own words. Its effect shows in the extracted parameters \\
User Role Extraction & F0--F1 & Selects the user's role from a fixed set to scope retrieval. It changes priority, not computation \\
\addlinespace
\multicolumn{3}{@{}l}{\textbf{R3: Data and Model Literacy}} \\
Statistics & F0 & Computes each graph's statistics. A wrong number is the one error the interaction cannot reveal \\
\addlinespace
\multicolumn{3}{@{}l}{\textbf{R4: Interface Mediation}} \\
Graph Generation & F0 & Builds graphs from predefined chart and data combinations, which keep encodings valid \\
Dashboard Generation & F0 & Assembles the selected graphs. Presentational, so no judgment is delegated \\
\addlinespace
\multicolumn{3}{@{}l}{\textbf{R5: Data-driven Insight}} \\
Annotation Selection & F0--F1 & The LLM picks three precomputed statistics to show over the graph, so none is invented or altered \\
\bottomrule
\end{tabularx}
\caption{The ten functionalities of our prototype, grouped by the role they serve, with the freedom granted to the LLM at each and the reason for it. Freedom levels: F0 deterministic response, F1 constrained selection, F2 grounded generation, F3 free generation. A functionality spans two levels where it decomposes into steps we implemented differently. Figure~\ref{fig:implementations}a places the same ten on the design space, with their locus of operation.} \label{tab:functionalities}
\end{table*}

\begin{figure*}[t]
    \centering
    \includegraphics[width=\textwidth]{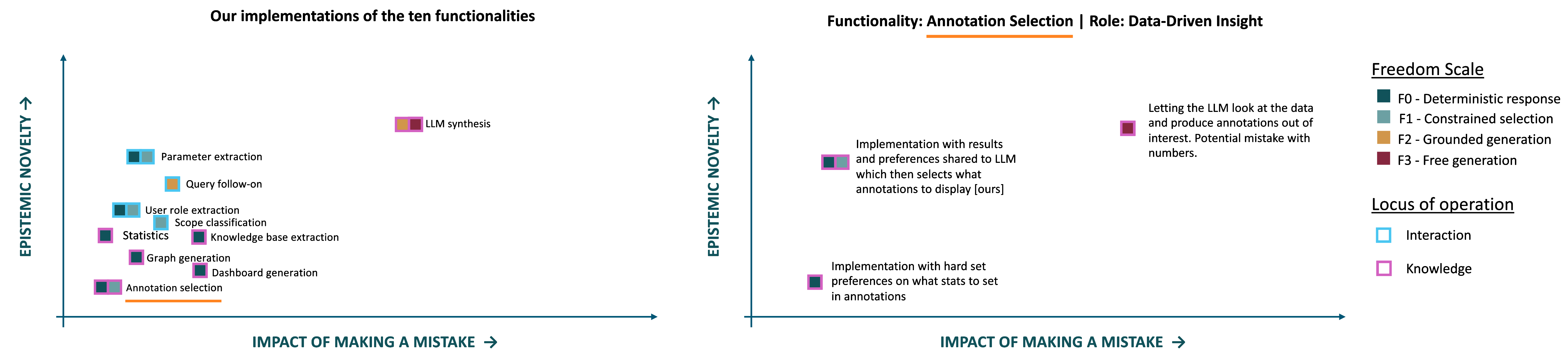}\\[2pt]
    \makebox[\textwidth][l]{%
        \makebox[0.4548\textwidth]{\small (a)}%
        \makebox[0.4228\textwidth]{\small (b)}}    
    \caption{
    (a) The ten selected implementations of functionalities of our prototype on the design space. A functionality shows two squares where it decomposes into steps implemented differently. Nine sit at low impact, and {\it LLM Synthesis} alone sits at high impact and reaches F3. (b) Three candidate implementations of {\it Annotation Selection} (underlined in orange in both panels): fixed preferences (bottom left), the LLM writing its own annotations from the data (upper right), and the adopted design, in which the LLM selects among precomputed statistics (middle left). The legend applies to both panels. Other candidate implementations are shown in the supplementary material.}
    \Description{Two diagrams side by side on the framework's two axes, "impact of making a mistake" (x) and "epistemic novelty" (y). (a) The ten functionalities of the prototype. Nine cluster at low-to-mid impact and varying novelty: {\it Annotation Selection}, {\it Dashboard Generation}, {\it Graph Generation} and {\it Statistics} near the bottom; {\it Scope Classification}, {\it User Role Extraction} and {\it Parameter Extraction} at mid-novelty; {\it Query follow-on} and {\it Knowledge Base Extraction} slightly higher. {\it LLM Synthesis} sits apart, alone at high impact and the highest novelty. Each functionality is marked by one or two coloured squares (two where it decomposes into differently implemented steps), coloured by freedom level per the "Freedom Scale" legend (dark teal F0, teal F1, gold F2, dark red F3), and outlined by locus of operation per the "Locus of operation" legend (cyan for Interaction, magenta for Knowledge). {\it Query follow-on} is F2, {\it LLM Synthesis} spans F2 and F3, and all other functionalities use only F0 or F1. (b) Three candidate implementations of {\it Annotation Selection}. Bottom left: fixed hard-set preferences on which statistics to display, marked with a single F0 square bordered for Knowledge locus. Middle left, at higher novelty: the adopted implementation, where computed results and preferences are shared with the LLM, which selects which annotations to display, marked with two squares, F0 and F1, both bordered for Knowledge. Upper right, at highest novelty and highest impact: letting the LLM read the data directly and produce annotations itself, noted as carrying potential for numerical mistakes, marked with a single F3 square bordered for Knowledge.}    
    \label{fig:implementations}
\end{figure*}

Figure~\ref{fig:implementations}a illustrates how we put our framework to use to decide how to implement the ten functionalities and their relative placement on the novelty-impact axes. Epistemic novelty varies considerably across them, from {\it Annotation Selection} at the low end to {\it Parameter Extraction} near the top, 
yet impact stays low for nine of the ten, and among these only \textit{Query Follow-On} exceeds F1.
{\it LLM Synthesis} is the exception on both counts, sitting alone in the upper right as the only functionality to reach F3 and the only one high on both axes, which is why we treat it separately in Section~\ref{sec:prototype-three}. 
The alternative implementations considered for each functionality are placed on the same axes in the supplementary material.

\subsection{Three functionalities in detail}
\label{sec:prototype-three}

Three functionalities show different parts of the scale in use: {\it Annotation Selection}, where the LLM could have generated annotations freely and we did not let it; {\it LLM Synthesis}, where we granted the most freedom; and {\it Query Follow-On}, where we allowed generation at the interaction locus.
\subsubsection*{Annotation Selection}
The {\it Annotation Selection} decides which statistics appear over a graph. Figure~\ref{fig:implementations}b sets out three ways of implementing it. On the cautious end, hard-set preferences fix in advance which statistics to display, which is deterministic but yields little the user could not have anticipated. At the other extreme, the LLM reads the data and writes annotations of its own, which reaches the highest novelty of the three with a higher risk of reporting inaccurate results. We took the middle option: the computed statistics and their interest weights are passed to the LLM, which selects three to surface as buttons over the graph. 
The rest stay behind the information button, so selection changes what is prominent rather than what exists. 
Each button explains what the statistic measures, not what it means for the data at hand, since reading significance into a number depends on knowing the programme and the region.

\subsubsection*{LLM Synthesis}
\begin{figure*}[t]
    \centering
    \begin{tabular}{@{}c@{\hspace{0.01\textwidth}}c@{}}
    \includegraphics[height=6.5cm]{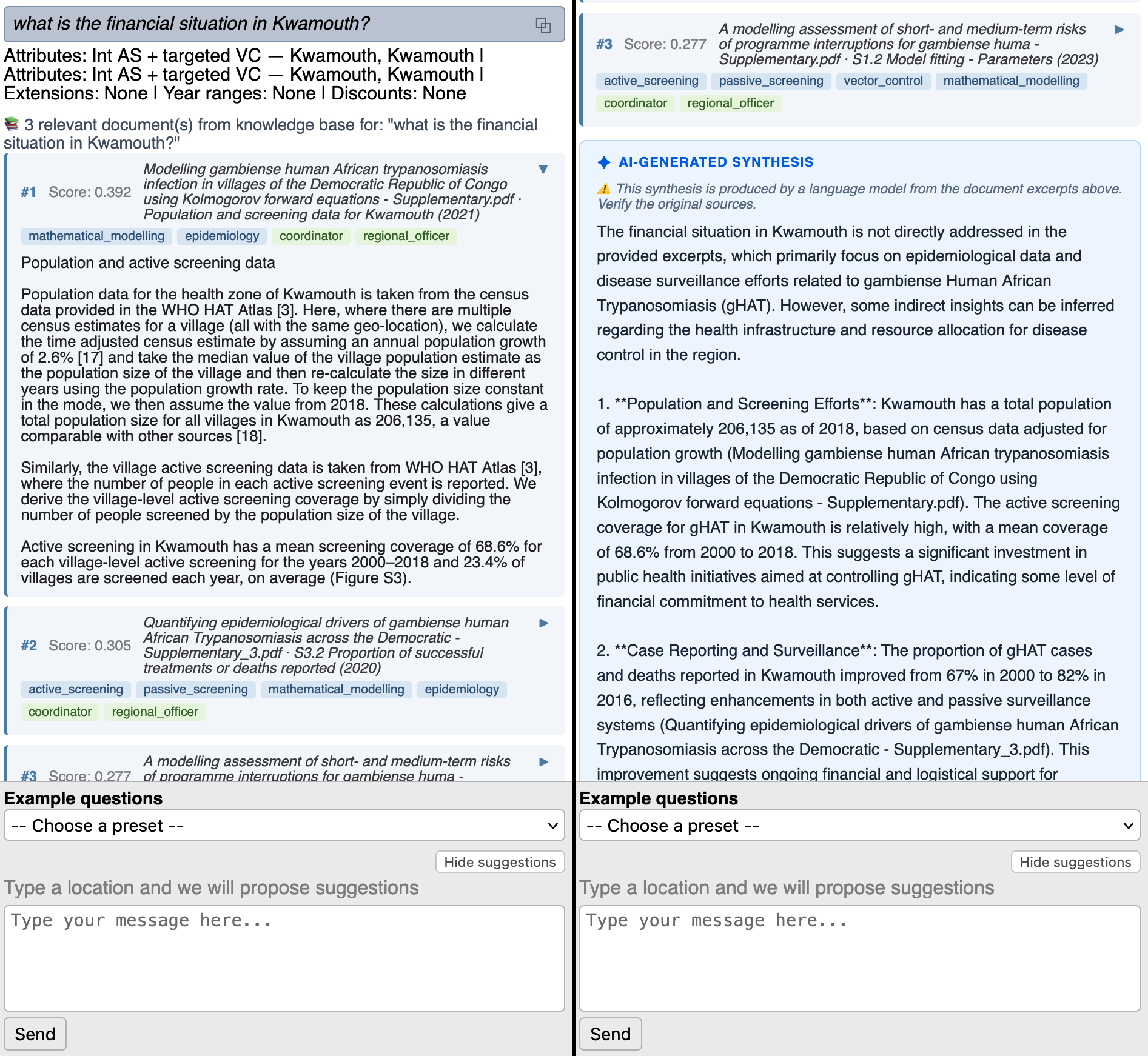} &
    \includegraphics[height=6.5cm]{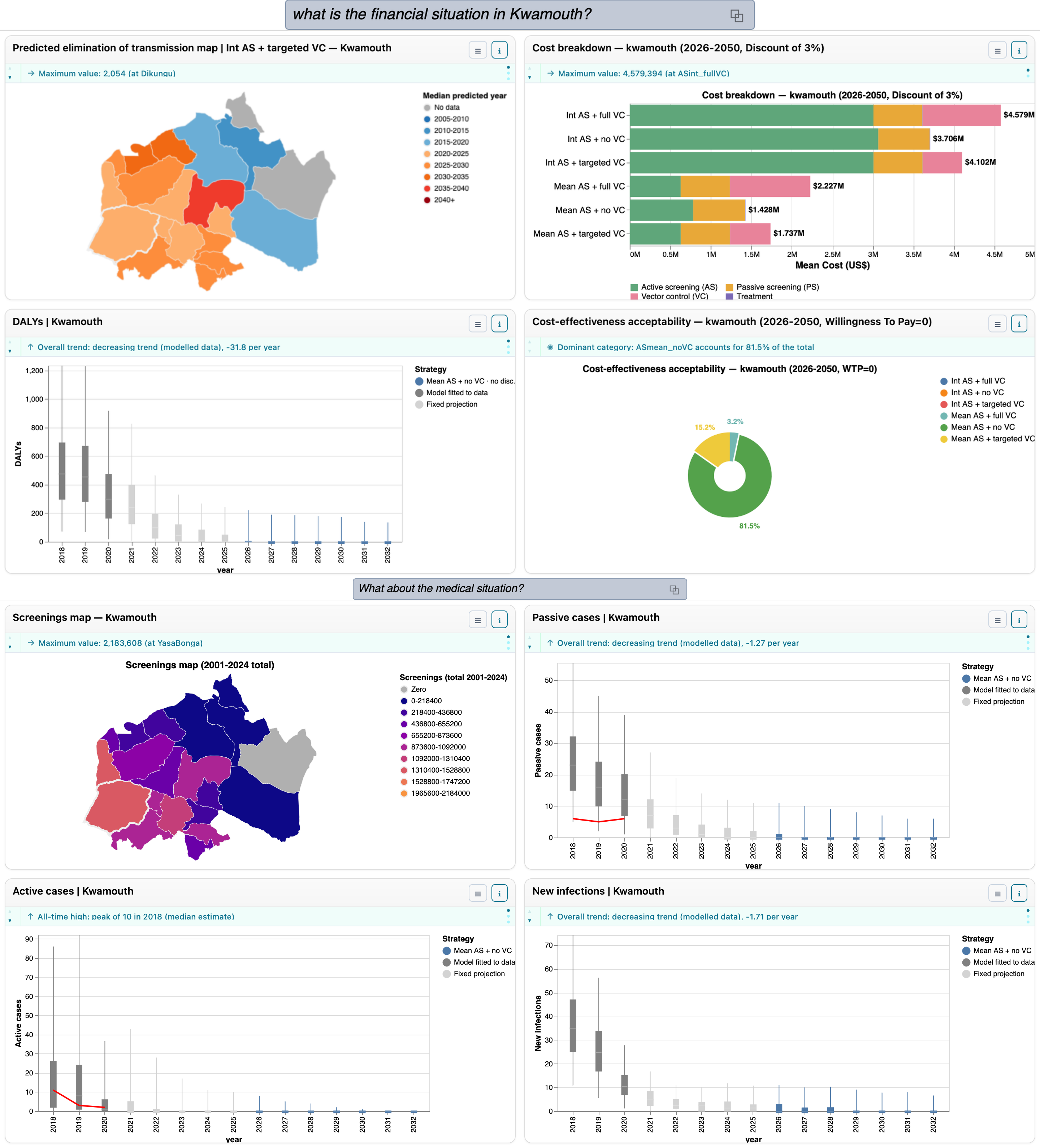} \\
    \small (a) & \small (b)
    \end{tabular}
    \caption{One exchange about Kwamouth. (a) The LLM panel for ``What is the financial situation in Kwamouth?'': the extracted parameters, the retrieved chunks with their scores (the first expanded to its source passage), and the synthesis labelled as AI-generated and naming its sources. (b) The dashboards for that query (top) and for the follow-up ``What about the medical situation?'' (bottom). The location is carried forward while the graphs follow the new focus.}
    \Description{(a) Two screenshots of the LLM panel placed side by side. The left one shows the query "What is the financial situation in Kwamouth?" at the top; below it, a line of extracted attributes covering intervention strategy, location, extensions, year ranges and discounts, then a note that three relevant documents were found. The first retrieved chunk is shown with a relevance score of 0.187, its document title and section, topic tags such as mathematical modelling and surveillance, and role tags for coordinator and regional officer; the chunk is expanded to reveal several paragraphs of the source text. The right one shows the third retrieved chunk with a score of 0.176 and its own topic and role tags, followed by a box headed "AI-generated synthesis" carrying a warning that the text is produced by a language model from the excerpts above and that the original sources should be verified. Below the warning, the synthesis discusses the financial situation of Kwamouth and names the source document inline. (b) Two dashboards, each headed by the query that produced it. The first query reads "What is the financial situation in Kwamouth?" and is followed by four graph cards: a choropleth map of the predicted year of elimination of transmission under intensified active screening with targeted vector control, annotated with a maximum value of 2,054; a horizontal stacked bar chart of mean cost in US dollars from 2026 to 2050 for six intervention strategies, broken down into active screening, passive screening, vector control and treatment, annotated with a maximum of 4,579,394 dollars; a box plot of DALYs by year, annotated with a decreasing trend of 31.8 per year; and a doughnut chart of cost-effectiveness acceptability across the same six strategies, annotated with one strategy accounting for 81.5 percent of the total. The second query reads "What about the medical situation?" and is followed by four further cards: a choropleth map of total screenings from 2001 to 2024 across the surrounding health zones, annotated with a maximum value of 2,183,608; a box plot of passive cases by year from 2018 to 2032, annotated with a decreasing trend of 1.27 per year; a box plot of active cases over the same years, annotated with an all-time high of 10 in 2018; and a box plot of new infections, annotated with a decreasing trend of 1.71 per year. Every card carries buttons in its top right corner for the full list of computed statistics and for the graph's selection parameters.}    
    \label{fig:exchange}
\end{figure*}

For queries that benefit from context (as judged by \textit{Scope Classification}), \textit{Knowledge Base Extraction} retrieves the three closest passages from a curated knowledge base of 122 documents (1{,}043 passages split offline by an LLM and embedded with Voyage AI's \texttt{voyage-3}); retrieval itself involves no LLM. \textit{LLM Synthesis} then writes an answer from these passages, in the manner of retrieval-augmented generation (RAG)~\cite{gao2023retrieval}. Summarising the passages is F2, but answering the query is F3, since the LLM goes beyond what was retrieved. Three measures therefore aim to make the synthesis checkable rather than reliable: the knowledge base holds only documents our epidemiologists vetted; each retrieved chunk is shown with its title and similarity score and expands in place (Figure~\ref{fig:exchange}a); and the synthesis is labelled as AI-generated, prompts the user to check the sources, and names the document each claim came from.

\subsubsection*{Query follow-on}
Queries often depend on what came before. If a user asks ``what is the financial situation in Kwamouth?'' and then ``what about the medical situation?'', the LLM rewrites the second as ``what is the medical situation in Kwamouth?'' before anything else runs (Figure~\ref{fig:exchange}b). Because the LLM composes this text, the functionality is F2. The rewrite itself is not displayed, but the extracted parameters shown with the results reveal whether the location was carried forward, so an error is visible and costs only a second query. The same freedom in {\it LLM Synthesis} costs far more, since an error there arrives as content the user may act on rather than as a parameter they can see and correct.

\section{Evaluation and findings}
\label{sec:eval}

\subsection{Approach}
\label{sec:evalapproach}
The evaluation is formative and reflective rather than a controlled summative study. 
The aim is to assess how well the design decisions described in Section~\ref{sec:prototype} balance the capabilities of an LLM against the prevalence and impact of mistakes. T1 and T2 evaluate the LLM-supported functionalities directly, and T3 evaluates the prototype as a whole.
\begin{itemize}[leftmargin=0.15em,itemsep=0pt,topsep=2pt,parsep=0pt]
    \item[] \textit{T1, Unit testing the F0 and F1 functionalities:} An automated test of intent parsing, in which the expected plan for each query is specified in advance. Ground truth is available in full. Three queries, each submitted thirty times directly to the integrated LLM model, returned the expected parameters on all 90 calls (details in the supplementary material).
    \item[] \textit{T2, Expert evaluation of end-to-end responses:}
    A guided evaluation by six members of the modelling team that developed the underpinning mathematical models. Each entered the same eleven queries into a live version of the prototype and rated the responses in terms of accuracy and usefulness. They were asked to flag errors and rate their potential impact, and report any high-level reflections. They hold the ground truth themselves, having generated the modelling results that the system reports.
    The queries were elicited from practitioners during the workshops and reviewed by the head of the national control programme. The full set and per-question results are in the supplementary material (Table~S3).
    \item[] \textit{T3, Stakeholder evaluation:} A user study in which five staff at the national control programme in \anoncountry{} entered queries of their own, chosen for their usefulness in preparing the programme's annual meeting where priorities for the year are set. They were also asked to identify which content is AI generated to assess their understanding. They are the intended stakeholders and interacted with the prototype on their own and filled out a survey with their observations.
    One of the five participants is also a co-author.
\end{itemize}
The participant numbers are small by design. Only the team that built the models holds the ground truth T2 requires, and expert reviews are an established way to evaluate visualisation tools \cite{tory2005evaluating}. T3 draws on the intended users within a single national programme. As suits a formative design study \cite{sedlmair2012design}, we aim to identify where and why design decisions fail rather than how often, so ratings are reported descriptively.
In T2 and T3, two authors jointly interpreted each free-text comment, alongside the ratings, error flag and severity the participant gave for that response, by identifying which functionality of the pipeline it concerned.

\subsection{The modelling team (T2): errors, severity and defaults}
\label{sec:evalmodellers}

\begin{figure}[t]
  \centering
  \includegraphics[width=\linewidth]{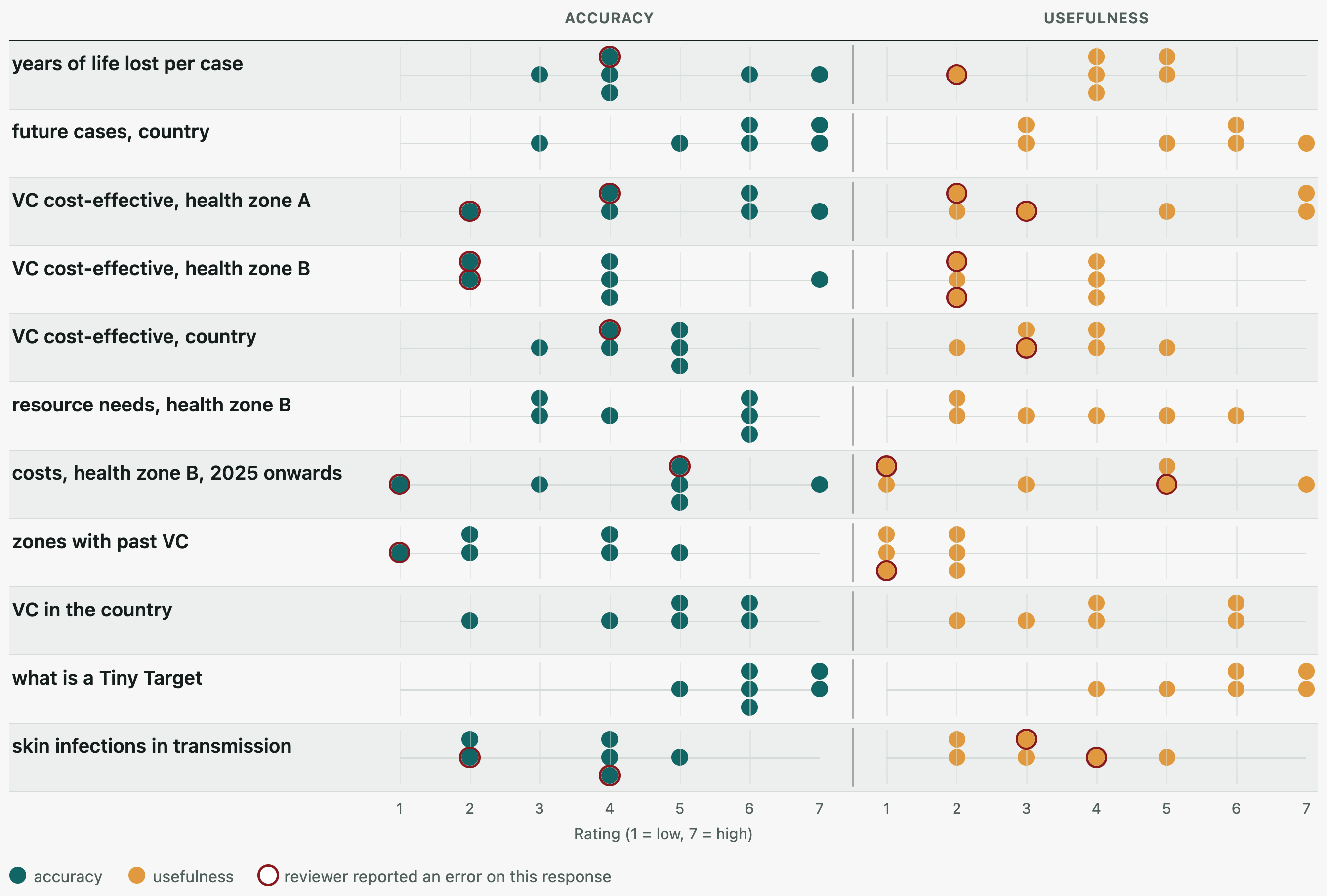}
  \caption{All 66 accuracy and usefulness ratings from the six T2 reviewers across the eleven queries (1–7 scale; tied ratings stacked). Ringed dots mark responses the reviewer flagged as containing an error. Health zone A is Yasa Bonga and B is Kwamouth (Table S3).}
  \Description{A two-column dot plot. Each row is one evaluation query, with an accuracy column on the left and a usefulness column on the right, separated by a vertical rule. Within each column, dots are placed along a 1 to 7 scale and stacked vertically where reviewers gave the same rating. Some dots have a
  dark red ring, indicating the reviewer reported an error in that response. Low ratings and error rings cluster on a small number of queries, notably those asking about costs and about past vector control, while other queries receive consistently high ratings with no reported errors. }
  \label{fig:evalratings}
\end{figure}

Six reviewers each entered the same eleven queries, giving 66 rated responses, shown individually in Figure~\ref{fig:evalratings} (mean accuracy 4.52, median 4.5; mean usefulness 3.80, median 4.0, both on a 7-point scale). Disagreement fell more between reviewers than between queries, with ratings for a single query often spanning four or five points. 
Reviewers flagged eleven responses as containing an error, and rated six of these ``6 out of 7 for severity". Their comments describe output that was misleading rather than merely unhelpful. Examples include a cost-effectiveness chart at a willingness-to-pay of zero, cases discounted at 3\% for a question involving no costs, and a screening map returned for a question about past vector control.
The severe error reports share a mechanism: each concerns a parameter the query did not determine and the system responded by assigning a value to that parameter without saying so. 
One reviewer states that ``\textit{it seems the tool is making assumptions about what objective/strategy the user is interested in, which is problematic in itself, but it's also not making these assumptions clear, which is worse.}''
The system was designed with default values because they are necessary for data selection, which is reasonable, but poor communication of these defaults is problematic.

Two further concerns were raised: the highest-rated response was flagged as concerning for drawing on material outside the knowledge base despite being correct, and on around half the queries a reviewer noted that the answer exists in the team's own published work, which the system either declined to draw on or failed to cite.

\subsection{Programme staff (T3): asking and reading}
\label{sec:evalusers}

Three of the five participants (P2, P4, P5) found it difficult to formulate a query, and the interface offers nothing to help a user move from an information need to a query the pipeline can serve.
Most treated the mismatch as their own failure of phrasing. Two did attribute a failure to the system, one observing that the data they had asked for exists in the database (P4), and one reporting an information panel still showing the previous health zone's statistics after the chart had moved (P5).

Asked which content they believed had been created with AI, three participants selected the synthesis alone---the one step the interface labels as generated---and two selected every category offered, including the modelled data in the charts. 
Only the two who selected every category included the translation step, which is generated and carries a small label.
No participant identified exactly which content had been generated.
This signals the importance of careful safeguards at the design and implementation level and not relying on disclaimers or user vigilance to mitigate the risks associated with LLM errors.

\subsection{Different expectations from the two groups}
\label{sec:evalsynthesis}

The modelling team judged answers against what they knew to be true, and so saw errors. Programme staff judged whether they could obtain what they wanted, and so saw phrasing problems. 
The two groups therefore saw different failures.
Placing a functionality in the design space thus requires knowing who will read its output. The groups also pulled in opposite directions: modellers wanted less hedging, more specificity and at times tighter constraints on the LLM, whereas programme staff asked for interpretation and commentary on the data. A structured framework gives designers a shared vocabulary in which to weigh such conflicting requirements against the implementation decisions they imply.

\section{Discussion }
\label{sec:discussion}

\subsection{Reflecting on the framework} 
\label{sec:disc-framework}

Using the framework to classify and decide on the implementations of our prototype, we found that every implementation could be placed on the novelty-impact axes and at a level of the freedom scale without recourse to categories outside the scheme (Figure~\ref{fig:implementations}a), so the framework served well as a descriptive design tool. 
Most of our functionalities cluster in the bottom-left quadrant. This conservative use of LLM capabilities is expected due to the low tolerance for error in the gHAT context. Designers of more explorative, lower-stakes systems can expect distributions that reach into the top-left quadrant. 
\textit{Knowledge Base Extraction} could also move from F0 to F1, with the LLM choosing among a longer ranked list, at little added impact; we leave this to future work.

The evaluation brought out two aspects the framework does not address. It grades how much of an output the LLM composes, but not how firmly that limit is held. Selection from a list can be validated against the list, whereas grounding cannot: the LLM is asked to stay within the retrieved material, and nothing checks that it did. Two steps at the same level can therefore offer very different assurance. More consequentially, whether an error can be caught depends on who is reading. The errors reported to us were not false values but wrong selections, correctly computed answers to a question other than the one asked, and nothing on the surface of such an output marks it as wrong. The modelling team recognised them because they knew what the right selection would have been, while programme staff could not have. 
Neither axis accounts for who reads the output. A designer placing a functionality therefore needs to know who will receive its output. The framework leaves this to the designer rather than making it explicit.
The silent defaults show that the framework places only the functionalities a designer identifies: assigning default values to unspecified parameters was a step we never listed as a functionality, and so never safeguarded. The updated prototype now displays them. Making that identification systematic, for instance by adapting failure mode and effects analysis \cite{stamatis2003failure}, is future work.

\subsection{When an LLM is warranted and design implications}
\label{sec:disc-implications}
Two criteria inform the choice of level. 
The first is enumerability. Where the acceptable outputs can be listed in advance, selection suffices: the LLM still interprets the query, which is why we used it, but cannot invent an output. This held for most of our functionalities.
The second is contribution: where the answer is a single fact already computed, such as a case count or a cost, the LLM would need only to phrase it, which keeps it at F2.
Applying constraints to LLM's capabilities comes with a cost. For instance, we withheld graph interpretation (e.g., the candidate implementation on top right in Figure~\ref{fig:implementations}b) because these outputs sit close to decisions and thus are risky. However, two national programme participants asked for precisely that, wanting the charts explained and commented on. The modelling team felt the constraint remains defensible, as it would be better to have no LLM explanation of the graphics rather than an explanation the team felt had a moderate probability of being incorrect or lacking nuance.

From F2 upwards, there need to be extra guardrails in place in the interface to signal LLM use since hard-coded constraints are not applied at these scales and the likelihood of errors increases. 
A label tells a reader only that a statement may be unreliable, whereas a reference to the source turns a doubt into something checkable, and it should attach to the statement rather than to the interface as a whole.

\subsection{Generalisability}
The prototype is specific to its modelling pipeline, knowledge base and working practices, but the framework is not restricted to gHAT. A designer of any interactive decision-support system that uses generative AI can decompose it into functionalities, ask at each what an unnoticed error would cost and how much of the output the LLM originated, and read the two together. Our evidence that this adds value comes from our own design process. Future work will need to test the framework with other designers and contexts.

\subsection{Limitations and future work}
\label{sec:disc-limitations}

There are several practical limitations in the prototype. 
Participants asked for data the system does not hold, village locations most prominently, and for the ability to modify records. Data availability, ethics and provenance, rather than engineering, stand in the way.
More readily addressable defects remain: the knowledge base holds English documents only, translated to French by the LLM when that language is selected, so French-speaking users read output that has passed through a generative step they cannot inspect.

For use beyond \anonproject{}, the constraint has an unanticipated benefit: selection from an enumerated set asks little of an LLM, so most of the system could run on a small, locally hosted LLM. Keeping the knowledge base up to date is harder: outdated documents are retrieved like current ones, and only experts can tell them apart.

\section{Conclusion}
\label{sec:conclusion}
Predictive modelling outputs can support operational decisions in gHAT elimination programmes, but they are hard to interpret without modelling expertise. This paper has argued that LLMs can address some of these interpretation gaps, but only if the freedom given to them to carry out functions is carefully designed.

We presented a framework that characterises each implementation of a functionality by the novelty it introduces, the impact of it making a mistake, and grades how much of its output an LLM composes. We illustrated its use in our decision-support prototype developed with national programme staff, and reported what three participatory workshops and an evaluation with two groups of experts taught us. Two lessons emerge from the observations: (1) Free generation should not be the default, since many functionalities that appear to require it are better built as selection from a set the designer can write down; (2) The appropriate level is not a technical determination but one that needs to be decided with the stakeholders. 
We anticipate that our framework will prove useful to others designing for settings where the question is not whether to use an LLM, but how much of the reasoning to hand over to an LLM at each step of an analytical workflow without compromising on reliability and quality where it matters.

\section*{Acknowledgements}

\textit{Tool use statement.} Claude Opus 5.5 was used to support manuscript drafting with heavy editing and verification by authors. Claude Opus 5.5, Claude Sonnet 5 and GPT 4o were used to assist with writing code. The authors take full responsibility for all the content.
\ifanon
\else
{\it Data}: We thank WHO for sharing HAT Atlas data \cite{Franco2022}.
The authors would like to thank Samuel Rashidi, Pathou Nganzobo, Tony Mempangato Pongo Shampa and Jacquies Makabuza, from PNLTHA-RDC, and Ching-I Huang, Emily Crowley, Jimmy McKendrick, Paul Brown, Samuel Sutherland and Rob Sunnucks from HAT MEPP for their feedback. We also thank other members of PNLTHA-RDC for participating in workshops leading to improvements of the interface.
{\it Funding}: This project was supported by the Gates Foundation (www.gatesfoundation.org); KA, KSR and CT through the HAT MEPP project [INV-061233], and SC and EMM through the TrypElim and GAMBIT projects [INV-030014 and INV-078633]. The conclusions and opinions expressed in this work are those of the authors alone and shall not be attributed to the Foundation.
Under the grant conditions of the Foundation, a Creative Commons Attribution 4.0 License has already been assigned to the Author Accepted Manuscript version that might arise from this submission.
{\it Data availability}: The source code of the prototype, the \anonproject{} model outputs it displays, and the anonymised workshop and evaluation data are available on Zenodo~\cite{allain2026supplement}. Running the prototype requires the user's own API keys for the LLM and embedding services, and its knowledge base must be rebuilt from the published documents listed in the record (Section~S5 of the supplementary material). Original data cannot be shared publicly because they are under the stewardship of the World Health Organization's HAT Atlas; our data-sharing agreement does not allow us to share that data. Original data are available from the WHO (contact neglected.diseases@who.int or visit \url{https://www.who.int/health-topics/human-african-trypanosomiasis/}) for researchers who meet the criteria for access to confidential data.
\fi

\newpage

\bibliographystyle{eg-alpha-doi}
\bibliography{references}

\end{document}